\documentclass[preprint2,twoside]{hwo}

\usepackage{graphicx}
\usepackage[version=4]{mhchem}
\usepackage{multirow}
\usepackage[table,xcdraw]{xcolor}
\usepackage{tabularx}
\usepackage{tcolorbox}

\input{hwo.h}

\begin{document}

\title{\textbf{\LARGE Testing False Positive Biosignature Scenarios with the Habitable Worlds Observatory}}
\author {\textbf{\large Edward W. Schwieterman$^{1}$, Joshua Krissansen-Totton$^{2}$, Jacob Lustig-Yaeger$^{3}$, Sukrit Ranjan$^{4,5}$, Natalie Hinkel$^{6}$, Eric Mamajek$^{7}$, Giada Arney$^{8}$, Ravi Kopparapu$^{8}$, Victoria Meadows$^{2}$, Stephanie Olson$^{9}$, and Niki Parenteau$^{10}$}}
\affil{$^1$\small\it University of California, Riverside, California, USA}
\affil{$^2$\small\it University of Washington, Seattle, Washington, USA}
\affil{$^3$\small\it Johns Hopkins University Applied Physics Laboratory, Laurel, Maryland, USA}
\affil{$^4$\small\it University of Arizona Lunar and Planetary Laboratory, Tucson, Arizona, USA}
\affil{$^5$\small\it Blue Marble Space Institute of Science, Seattle, Washington, USA}
\affil{$^6$\small\it Louisiana State University, Baton Rouge, Louisiana, USA}
\affil{$^7$\small\it Jet Propulsion Laboratory, Pasadena, California, USA}
\affil{$^8$\small\it NASA Goddard Space Flight Center, Greenbelt, Maryland, USA}
\affil{$^9$\small\it Purdue University, West Lafayette, Indiana, USA}
\affil{$^{10}$\small\it NASA Ames Research Center, Mountain View, California, USA}
\affil{\small\it Prepared as part of the Living Worlds Working Group.}

\author{\footnotesize{\bf Endorsed by:} Narsireddy Anugu (Georgia State University), Russell Blair (Chapman University), Kara Brugman (Arizona State University), Douglas Caldwell	(SETI Institute), Jessie Christiansen (Caltech), Jaime Crouse (Johns Hopkins University/NASA GSFC), Theresa Fisher (University of Arizona), Megan Gialluca (University of Washington), Kenneth Goodis Gordon (University of Central Florida), Sonny Harman (NASA Ames Research Center), Alen Kuriakose (KU Leuven, Belgium), Coralie Neiner (Paris Observatory, France), Sarah Peacock (UMBC/NASA/GSFC), Joe Renaud (UMD / GSFC), Arnaud Salvador (German Aerospace Center (DLR)),	Aniket Sanghi (Caltech), MaggieBeth Turcotte (NASA GSFC (CRESST/SURA)), Connor Vancil (UCSB) 
}



\begin{abstract}
The search for life is one of the primary science cases for the Habitable Worlds Observatory. Important potential biosignatures include molecular oxygen (\ce{O2}) and its photochemical proxy ozone (\ce{O3}), which could signify the presence of a global biosphere powered by oxygenic photosynthesis, as is the case for Earth. However, some proposed planetary processes—such as a runaway greenhouse coupled with massive hydrogen escape—could lead to the abiotic accumulation of substantial free \ce{O2}. It is unknown how common these processes are. We propose collecting a valuable control sample for interpreting oxygen-based biosignatures on temperate and potentially habitable planets by searching for \ce{O2} and/or \ce{O3} on non-habitable planets. These non-habitable planets will include those that receive too much radiation (i.e., located in the “Venus Zone”) and those for which habitable conditions can be excluded through spectral characterization, such as a lack of water vapor. We identify near-UV sensitivity (0.25-0.40 $\mu$m) as a key capability for detecting \ce{O3} on hypothetical \ce{O2}-enriched Venus Zone planets, where shorter wavelengths confer advantages for inner-working-angle (IWA) and thus implied yield. If we find abiotic \ce{O2} is uncommon on non-habitable planets, we can be more confident in our interpretation of \ce{O2} as a biosignature on habitable worlds. On the other hand, the detection of substantial \ce{O2} and/or \ce{O3} on non-habitable planets would validate some predictions for planetary atmospheric evolution and demand stricter contextual standards of evidence for potential biosignatures that may be detected in the main HWO sample of candidate ExoEarths.  
\\
\\
\end{abstract}

\vspace{2cm}

\section{Science Goal}

Search for signs of detectable oxygen on non-habitable planets to validate or falsify scientific hypotheses about abiotic atmospheric oxygenation in terrestrial atmospheres.
\begin{itemize}
    \item \textbf{Motivating Science Question:} “How prevalent are abiotic planetary processes that produce spectrally detectable \ce{O2} and/or \ce{O3} on exoplanets?”
\end{itemize}

\section{Science Objective}

Characterize planets outside the traditional habitable zone to find spectral indicators of molecular oxygen (\ce{O2}) or ozone (\ce{O3}) that coincide with current or past runaway greenhouse processes or environments without signs of water. Additionally, search for planets with high oxygen partial pressures (P$_{O2}$ $>$ 0.5 bar), which are consistent with a history of runaway water loss and oxygen retention, but inconsistent with potential negative biological feedbacks and biogeochemical cycles. These planets may be searched for both outside and within the habitable zone (HZ), so long as sufficient spectral characterization can be conducted to rule out habitability in scenarios where it cannot be ruled out by instellation alone. \textbf{A null result would increase our confidence that the apparent signs of life detected in planetary atmospheres inside the HZ are genuine and support the primary science case of HWO.}

\begin{figure*}[ht!]
    \centering
    \includegraphics[width=0.85\textwidth]{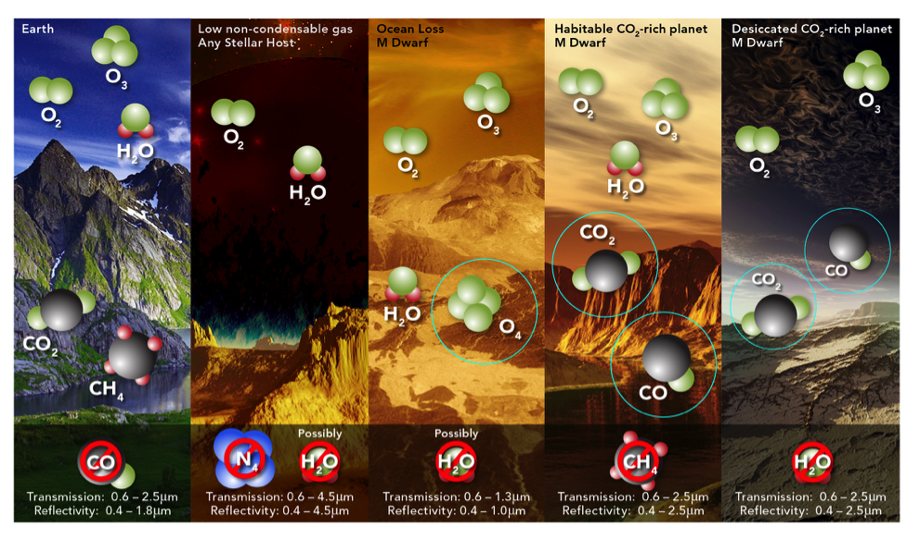}
    \caption{Visualization of proposed planetary processes that could lead to detectable abiotic \ce{O2} and/or \ce{O3} and molecules whose presence or absence could spectrally fingerprint that scenario. While abiotic \ce{O2} accumulation from H loss is thought to be favored in M dwarf HZs due to their extended pre-main sequence phases, it is also predicted to accumulate in the Venus Zone of Sun-like stars \citep{luger2015extreme}, potentially including regions between the optimistic and conservative inner edges of the habitable zone. Reproduced from \citet{meadows2017reflections}, Figure 5, under CC BY-NC 4.0 (\url{https://creativecommons.org/licenses/by-nc/4.0/}). Illustration credit: R. Hasler, V. Meadows, and S. Domagal-Goldman.}
    \label{fig:fig1}
\end{figure*}

\begin{figure*}[ht!]
    \centering
    \includegraphics[width=0.85\textwidth]{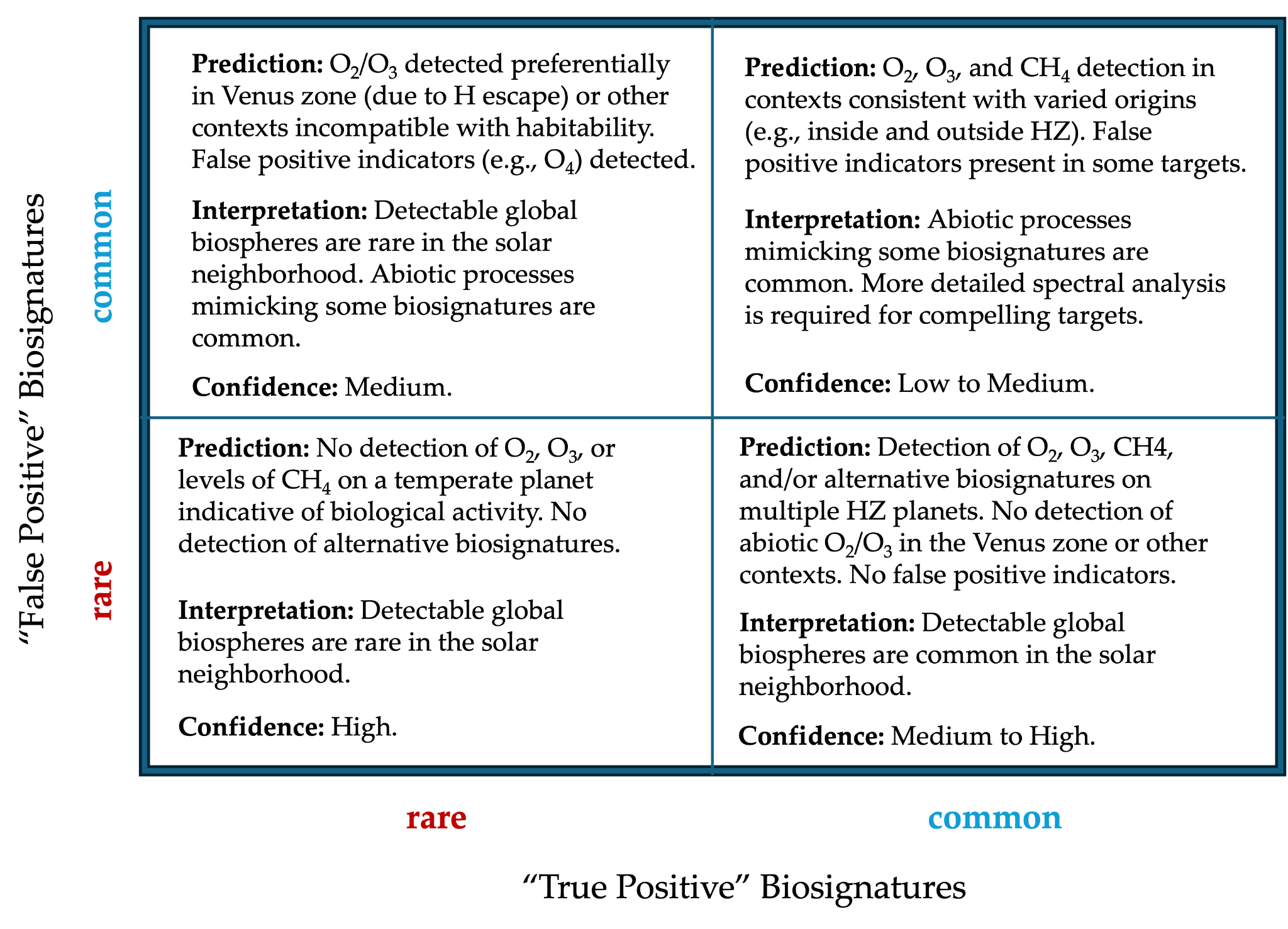}
    \caption{Simple logic matrix describing testable hypotheses and resulting interpretations of “True Positive” and “False Positive” biosignatures depending on how intrinsically rare or common they are. Adapted from the shared Living Worlds SCDD logic matrix (see also \citealp[Figure 8]{arney2026livingworlds}); heading omitted.}
    \label{fig:fig2}
\end{figure*}

\subsection{Justification}

Multiple scenarios for abiotic \ce{O2} buildup have been proposed that could operate in the HZ, including H loss (and O retention) from runaway greenhouses \citep[e.g.,][]{luger2015extreme} and photochemical decomposition of \ce{CO2} atmospheres \citep[e.g.,][]{gao2015stability}. These scenarios and others are reviewed by \citet{meadows2017reflections} and \citet{meadows2018exoplanet} and are summarized in Figure~\ref{fig:fig1}. We do not yet know how intrinsically likely these scenarios are, but we predict that they are more likely outside the traditional HZ, in the “Venus Zone” where irradiation is high enough to cause a runaway greenhouse, but not enough to completely deplete the atmosphere \citep{ostberg2023demographics}.  In fact, the absence of free \ce{O2} in the atmosphere of Venus has been used to quantify limits on its initial water inventory given limitations on the oxygen sinks of the planet \citep{chassefiere1996hydrodynamic, chassefiere2012evolution, krissansen2021venus, warren2023narrow}. Other factors, such as bulk abundances and the properties of the magma ocean, could strongly impact the possibility of remaining free \ce{O2} after the magma ocean phase, which could persist for geological time if the sinks for \ce{O2} are exhausted \citep{schaefer2016predictions, wordsworth2018redox}.  We propose \textbf{collecting a key control sample for oxygen-based biosignatures} by assessing the frequency of confirmed abiotic \ce{O2}/\ce{O3} scenarios around HWO target stars to advance HWO’s overall goal of detecting life outside the solar system.

\subsection{Benefits of Our Proposed Science Case}

\begin{figure*}[h!]
    \centering
    \includegraphics[width=0.88\textwidth]{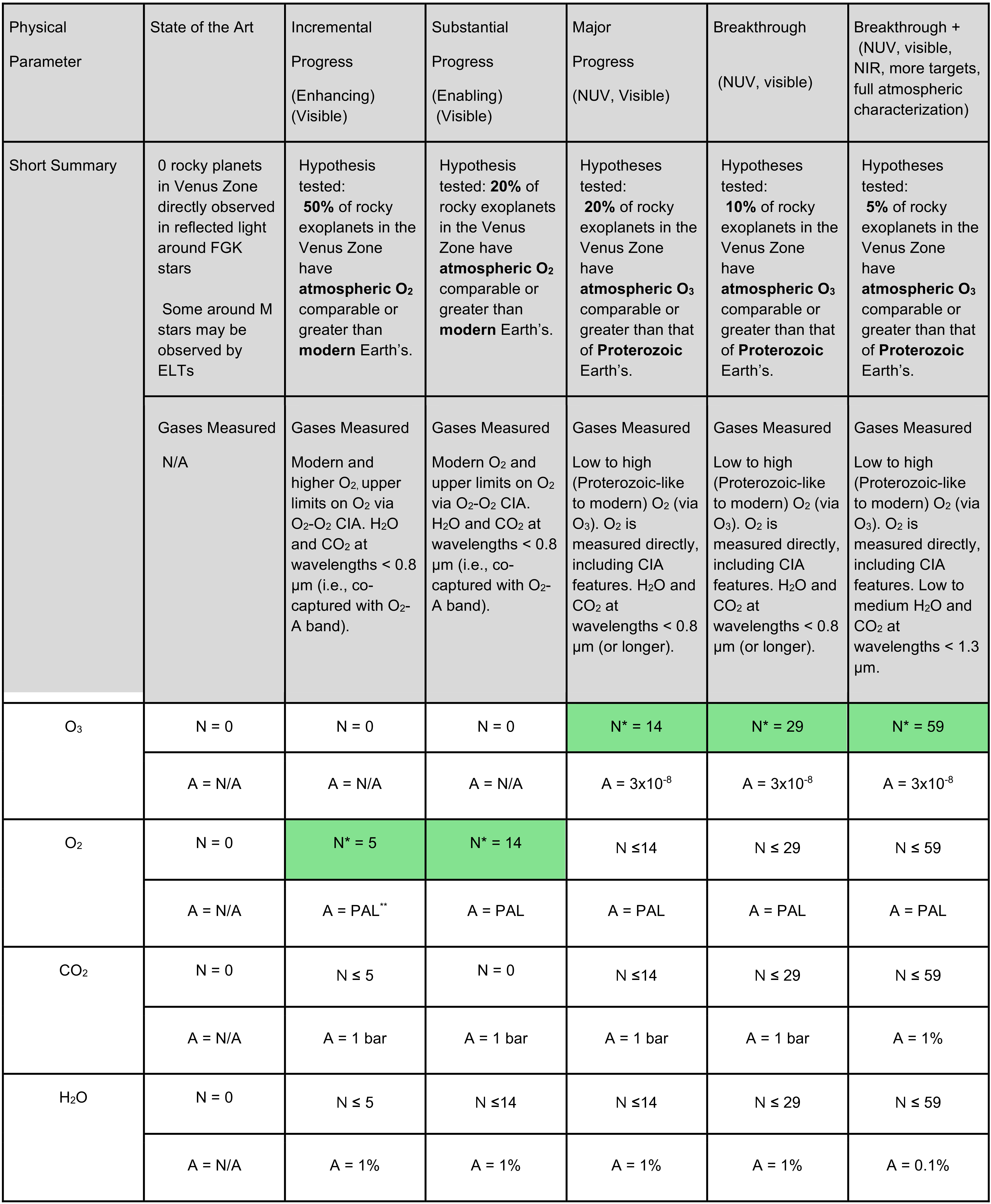}
    \caption{Physical parameters and number of targets required for abiotic \ce{O2} “false positives” search on rocky planets. Columns denote progress in the search for these (unconfirmed) biosignature false positives and corresponding constraints on the prevalence of the abiotic \ce{O2} production mechanisms on terrestrial planets in the solar neighborhood. Rows denote required physical parameter measurements and the number of accessible targets. The variable “A” represents the required abundance (mixing ratio) constraint. The variable “N” is the number of planets that must be observed to rule out each column’s prevalence scenario (X\%) to 2$\sigma$ (95\% confidence). \\
    *Essential for science case; other gases preferred for context\\
    **PAL = Present Atmospheric Level
}
    \label{fig:fig3}
\end{figure*}

If we confirm that abiotic false positive \ce{O2} scenarios are rare, then we can be more confident in the potential detection and interpretation of biosignatures with HWO. If we find that abiotic false positive \ce{O2} scenarios are common, then we must be more cautious in interpreting potential biosignatures. Figure~\ref{fig:fig2}, reproduced from the main Science Case Development Document (SCDD) of Living Worlds, describes predictions and interpretations for scenarios where the 'true positive' and 'false positive' biosignatures are common or rare. This science case will expand the effective sample size of HWO targets that provide important context for biosignatures beyond the target $\sim$25 ExoEarth candidates recommended by Astro 2020 \citep{Astro2020}. ExoEarth candidates are defined as rocky planets with radii 0.6-1.4 R$_{\earth}$ located within the conservative habitable zone \citep{stark2019exoearth}. Given sufficient sample sizes, correlations with system parameters (such as host spectral type and system age) can also be assessed, or upper limits can be calculated (see Figure~\ref{fig:fig3}).

\section{Physical Parameters}

Our goal is to search for molecular oxygen and/or ozone on non-habitable planets. Thus, we need to characterize the planetary orbits to make this determination. In addition, assessment of planetary atmospheres should include:

\begin{itemize}
    \item Ozone (\ce{O3}), which could indicate trace levels of abiotic oxygen, could be false positives for Proterozoic Earth-like planets (e.g., f$_{amt-\ce{O2}}$ $\lesssim$ 1\%).
    \item Oxygen partial pressures (p$_{\ce{O2}}$), measured by features that are most sensitive to pressure (e.g., \ce{O2}-\ce{O2} collision-induced absorption or CIA). 
    \item Water vapor (\ce{H2O}), which, if absent, would be indicative of a post-runaway state. If present in a high enough abundance, water vapor could be indicative of a current runaway state (along with other spectral features). 
    \item Carbon dioxide (\ce{CO2}), which, if present in a high enough abundance, could be indicative of a post-runaway state. 
    \item Total surface pressure, which, in combination with \ce{CO2} mixing ratios, could exclude habitable surface conditions. 
    \item Planetary albedo may offer information about the history of atmospheric evolution, including the presence of sulfuric acid hazes that could indicate a post-runaway state.
    \item Orbital characterization and determination of semimajor axis and eccentricity, which will help us to interpret the planetary climate and assess the likely history of atmospheric evolution. 
\end{itemize}

These physical parameters are further elaborated and quantified in Figure~\ref{fig:fig3}, which summarizes the hypotheses tested, the number or targets required, and the identity of the gases that should be spectrally characterized along with their upper and lower limitsin order to quantify the prevalence of putative oxygen-based biosignatures present on non-habitable planets. For planets that can be confirmed non-habitable based on instellation alone, only \ce{O3} or \ce{O2} (non-)detections are required. This is important because \textbf{inner-working-angle (IWA) constraints will allow for substantially greater yield for \ce{O3} features than for any other gases, mitigating the yield penalty for characterizing planets interior to the inner edge of the HZ}. However, in the cases where it is possible, constraining \ce{H2O} and \ce{CO2} would provide a useful context for the likely atmospheric evolution of the planet. They can be used to rule out habitable scenarios for cases that cannot be excluded based solely on instellation (planet-star distance). The sum of the two preceding scenarios should be $\geq$ N in Figure~\ref{fig:fig3}.

\subsection{How Many Targets Are Needed?}

The number of exoplanet candidates (N$_{ec}$) required to constrain the fraction of planets with a given characteristic x ($\eta_{x}$) at a given confidence level (c) can be written as:

\begin{equation}
N_{ec} = \frac{log(1-c)}{log(1-\eta_X)}
\label{eq:nec}
\end{equation}

\begin{figure*}[ht!]
    \centering
    \includegraphics[width=0.75\textwidth]{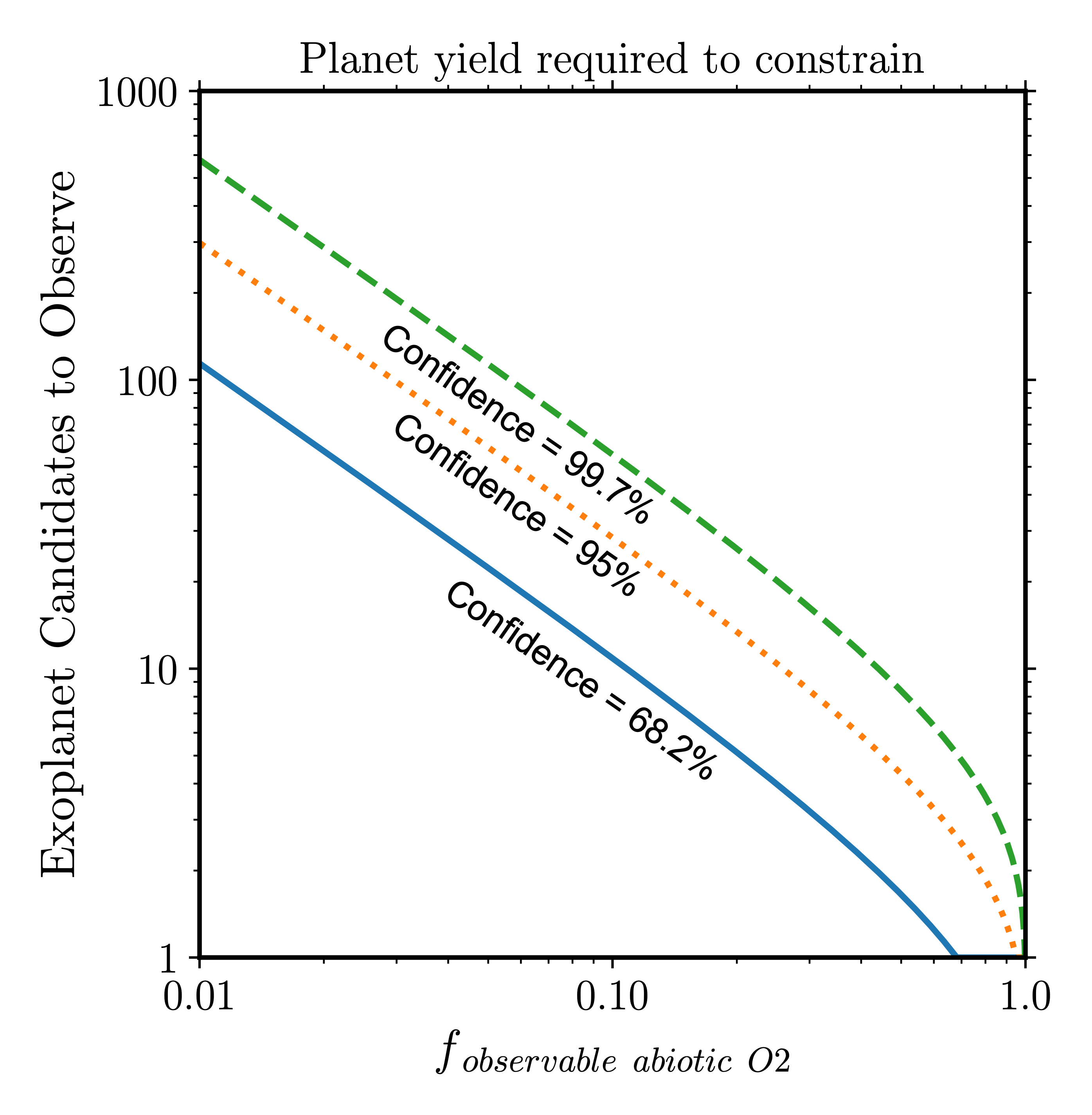}
    \caption{Graphical representation of Equation (1). The number of candidate planets that must be observed to constrain various fractions of planets with observable false positive biosignature indicators for given confidence levels.}
    \label{fig:fig4}
\end{figure*}

Following \citet{stark2019exoearth}, Figure~\ref{fig:fig4} shows the number of candidate planets that are required to be observed to yield evidence of abiotic \ce{O2}/\ce{O3} (N$_{ec}$ in Eqn.~\ref{eq:nec}), depending on the intrinsic fraction of those planets with abiotic \ce{O2} ($\eta_{x}$), at confidence levels (c) of 68\%, 95\%, and 99.7\%. 

Following the approach in the main Living Worlds science case, we calculate the number of targets needed to reach “substantial”, “major,” “breakthrough,” and “breakthrough+” progress thresholds by combining results from Eqn.~\ref{eq:nec} and progressive wavelength coverage assumptions that acknowledge the possible absence of an NUV (0.25-0.4 $\mu$m)  coronagraph (“substantial” Progress ) and the IWA penalty applied to planetary characterization at longer wavelengths. \textbf{Increased yields due to more favorable IWAs strongly motivate the inclusion of an NUV coronagraph for this science case.} The Hartley-Huggins \ce{O3} UV band is a sensitive probe of \ce{O2} \citep{reinhard2017false, damiano2023reflected}, so lower limits on \ce{O2} abundance can be reasonably set without necessarily having access to the \ce{O2}-A band at 0.76 $\mu$m. We note that the “+” in the suggested wavelength indicates that additional wavelength coverage is needed if candidates cannot be excluded as habitable from irradiation alone.  In this case, NIR coverage to at least 1.0 $\mu$m would be preferred to capture the 0.94 $\mu$m water band. Ideally, spectral coverage would extend to 1.3 $\mu$m, which includes additional \ce{H2O}, \ce{CO2}, and \ce{O2} bands with the longest wavelength cutoff determined by the 1.27 $\mu$m \ce{O2}-\ce{O2} CIA band. 

\begin{itemize}
   \item \textbf{14 targets} (\underline{0.4-0.8+ $\mu$m}) to test the hypothesis that 20\% of rocky exoplanets in the Venus Zone have atmospheric \ce{O2} comparable or greater than modern Earth’s (95\% confidence).
   \item \textbf{14 targets} (\underline{0.25-0.4+ $\mu$m}) to test the hypothesis that 20\% of rocky exoplanets in the Venus Zone have atmospheric \ce{O3} (proxy for \ce{O2}) comparable or greater than that of Proterozoic Earth’s.
   \item \textbf{29 targets} (\underline{0.25-0.4+ $\mu$m}) to test the hypothesis that 10\% of rocky exoplanets in the Venus Zone have atmospheric \ce{O3} (proxy for \ce{O2}) comparable or greater than that of Proterozoic Earth’s.
   \item \textbf{59 targets} (\underline{0.25-1.3+ $\mu$m}) to test the hypothesis that 5\% of rocky exoplanets in the Venus Zone have atmospheric \ce{O3}  (proxy for \ce{O2}) comparable or greater than that of Proterozoic Earth’s with full planetary context.
\end{itemize}

\begin{figure*}[ht!]
    \centering
    \includegraphics[width=0.85\textwidth]{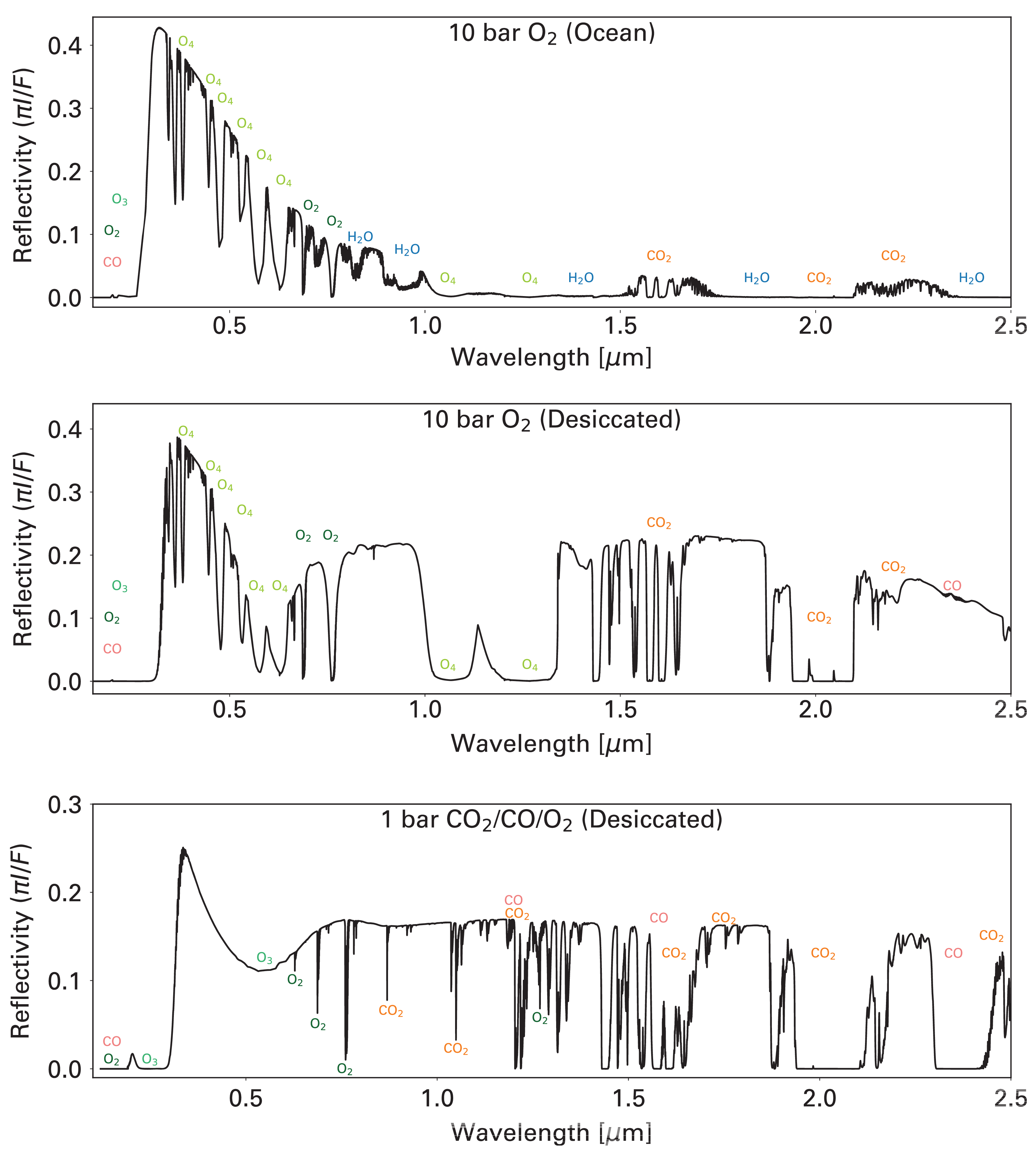}
    \caption{Simulated spectra of planets with abiotic \ce{O2}. First panel: 10-bar, abiotic, \ce{O2}-rich atmosphere retaining a surface ocean. Second panel: 10-bar, abiotic, \ce{O2}-rich atmosphere following complete desiccation and loss of the ocean. Bottom panel: desiccated, \ce{CO2}-rich atmosphere photochemically altered to \ce{CO2}/\ce{CO}/\ce{O2} due to the absence of hydrogen-dependent catalysts. Compare with the conceptual illustrations in Figure~\ref{fig:fig1}. Adapted from \citet{meadows2018exoplanet}, Figure 8, under CC BY-NC 4.0 (\url{https://creativecommons.org/licenses/by-nc/4.0/}); Earth-like comparison panel omitted.}
    \label{fig:fig5}
\end{figure*}

\section{Description of Observations}

Determining the fraction of oxygenated planets in the Venus Zone will require UV-Visible-NIR (0.2-1.3 $\mu$m) at angular separations that put the planet inside the inner edge of the traditional habitable zone for a substantial fraction of its orbit. Orbital characterization will be required to confirm whether the planet is in the Venus Zone and is likely to be in a runaway or post-runaway state, and inform the likely history of atmospheric loss. Determining orbital eccentricity will help assess the time-averaged installation of the planet. It will be especially important for cases where the planet is located near the boundary of the inner habitable zone. We identify two complementary and potentially overlapping search approaches, which are informed by predictions for the spectral appearance of planets with abiotic \ce{O2} and/or \ce{O3} (Figure~\ref{fig:fig5}).
\\

\begin{tcolorbox}[colback=blue!10!white, colframe=blue!75!black, title=Search Strategy 1: UV Detection of \ce{O3} in Venus Zone]
    \begin{itemize}
        \item UV \ce{O3} is sensitive to low abundances of \ce{O2}.
        \item All \ce{O2} false positive scenarios predict spectrally active \ce{O3} revealed by UV Hartley band (0.25-0.35 $\mu$m).
        \item It may be possible abiotic \ce{O3} is common while Earth-like \ce{O2} ($\approx$0.2 bar) is not.
        \item Shorter wavelengths provide more favorable IWAs given smaller planet-star separations inside IHZ.
        \item Wavelength range 0.25-0.4 $\mu$m is essential, 0.25-1.3 $\mu$m needed for planetary context (\ce{CO2}, \ce{H2O}, \ce{O2}) if habitability cannot be excluded based on instellation alone.
    \end{itemize}
\end{tcolorbox}

\begin{tcolorbox}[colback=green!10!white, colframe=green!75!black, title=Search Strategy 2: \ce{O2} Partial Pressures Too Large to be Biologically Produced]
    \begin{itemize}
        \item p$_{\ce{O2}}$ $>$ 0.5 bar is inconsistent with biogeochemical feedbacks but consistent with past water loss, H escape, and O retention. 
        \item Search for collision-induced absorption of \ce{O2}-\ce{O2} at 0.345, 0.36, 0.38. 0.445, 0.475, 0.53, 0.57, 0.63, 1.06, 1.27 $\mu$m (entire range not necessarily needed) in addition to \ce{O2} at 0.63, 0.69, and 0.76 $\mu$m features indicative of high \ce{O2}.
        \item Search conducted inside and outside HZ.
        \item Wavelength range 0.4-0.8 $\mu$m essential; 0.25-1.3 $\mu$m preferred.
        \item IWA penalty may limit target yield in NIR.
    \end{itemize}
\end{tcolorbox}

\textbf{The best-case scenario for this science case motivates spectroscopic observations from 0.25 to 1.3 $\mu$m:}

\begin{itemize}
   \item NUV observations from 0.25-0.4 $\mu$m to capture the \ce{O3} Hartley-Huggins bands (0.2 - 0.35 $\mu$m) and adjacent continuum, which can probe \ce{O2} partial pressures less than or substantially less than those of modern Earth. The presence of \ce{O2} could also be inferred if direct access to \ce{O2} features is limited by IWA constraints. 
   \item NUV-Visible (0.25-0.8 $\mu$m) observations that capture the 0.345, 0.36, 0.38, 0.445, 0.475, 0.53, 0.57, and 0.63 $\mu$m \ce{O2}-\ce{O2} CIA bands, which are diagnostic of \ce{O2} partial pressures substantially above those of modern Earth \citep{misra2014using, schwieterman2016identifying}. 
   \item Visible-NIR observations (0.4-1.3 $\mu$m) that capture the \ce{O2}-B (0.69 $\mu$m), \ce{O2}-A (0.76 $\mu$m), 1.06 $\mu$m \ce{O2}-\ce{O2} CIA band, and 1.27 $\mu$m \ce{O2} and \ce{O2}-\ce{O2} bands, which can likewise diagnose partial \ce{O2} pressures higher than that of modern Earth. This wavelength range would also capture \ce{H2O} (0.73, 0.82, 0.94 $\mu$m) and \ce{CO2} (0.87, 1.05, 1.21 $\mu$m), which can help inform the planetary context.
\end{itemize}

\section{Impact on Requirements}

\begin{itemize}
\item \textbf{UV observations:} Our science case requires NUV imaging spectroscopy to capture \ce{O3} abundances (0.25-0.4 $\mu$m). Details are given above and in Figure~\ref{fig:fig3}. Without near-UV capability, our science case would be limited to searching for \ce{O2} on non-habitable planets, which would exclude detection of Proterozoic Earth-like levels of \ce{O2}, and lose the IWA and consequent candidate yield advantage conferred by planetary characterization at shorter wavelengths.
\item \textbf{Long wavelength observations ($>$ 1.5 $\mu$m):} Wavelength coverage to 1.3 $\mu$m would be sufficient to capture the strongest \ce{O2}-\ce{O2} CIA band at 1.27 $\mu$m and several \ce{H2O} and weak \ce{CO2} bands that could be used to determine whether the planet is currently experiencing a runaway greenhouse, has experienced a runaway greenhouse in the past, or is in a state of \ce{CO2} decomposition due to lack of hydrogen catalysts. 
\item \textbf{Timing of observation in different bands:} Phase effects will impact the planetary spectrum, but the timing of observations in different bands is not necessary for interpretation. 
\item \textbf{High spectral resolution:} Modest resolving power for R $\sim$100-200 in the VIS-NIR and R $\sim$7 in the UV is sufficient, based on the results from the main Living Worlds SCDD. 
\item \textbf{Other requirements:} We do not anticipate the need for high spatial resolution, large field of view, large field of regard, rapid response, or high temporal resolution for this science case. 
\end{itemize}



\bibliography{author.bib}

@book{Astro2020,
  title={Pathways to Discovery in Astronomy and Astrophysics for the 2020s},
  author={{National Academies of Sciences, Engineering, and Medicine}},
  publisher={The National Academies Press},
  year={2023},
  doi = {10.17226/26141},
  adsurl = {https://ui.adsabs.harvard.edu/abs/2021pdaa.book.....N},

}

@article{meadows2017reflections,
  title={Reflections on O2 as a biosignature in exoplanetary atmospheres},
  author={Meadows, Victoria S},
  journal={Astrobiology},
  volume={17},
  number={10},
  pages={1022--1052},
  year={2017},
  publisher={Mary Ann Liebert, Inc. 140 Huguenot Street, 3rd Floor New Rochelle, NY 10801 USA},
  doi={10.1089/ast.2016.1578}
}

@article{gao2015stability,
  title={Stability of CO2 atmospheres on desiccated M dwarf exoplanets},
  author={Gao, Peter and Hu, Renyu and Robinson, Tyler D and Li, Cheng and Yung, Yuk L},
  journal={The Astrophysical Journal},
  volume={806},
  number={2},
  pages={249},
  year={2015},
  publisher={IOP Publishing},
  doi={10.1088/0004-637X/806/2/249}
}

@article{luger2015extreme,
  title={Extreme water loss and abiotic O2 buildup on planets throughout the habitable zones of M dwarfs},
  author={Luger, Rodrigo and Barnes, Rory},
  journal={Astrobiology},
  volume={15},
  number={2},
  pages={119--143},
  year={2015},
  publisher={Mary Ann Liebert, Inc. 140 Huguenot Street, 3rd Floor New Rochelle, NY 10801 USA},
  doi={10.1089/ast.2014.1231}
}

@article{meadows2018exoplanet,
  title={Exoplanet biosignatures: understanding oxygen as a biosignature in the context of its environment},
  author={Meadows, Victoria S and Reinhard, Christopher T and Arney, Giada N and Parenteau, Mary N and Schwieterman, Edward W and Domagal-Goldman, Shawn D and Lincowski, Andrew P and Stapelfeldt, Karl R and Rauer, Heike and DasSarma, Shiladitya and others},
  journal={Astrobiology},
  volume={18},
  number={6},
  pages={630--662},
  year={2018},
  publisher={Mary Ann Liebert, Inc. 140 Huguenot Street, 3rd Floor New Rochelle, NY 10801 USA},
  doi={10.1089/ast.2017.1727}
}

@article{chassefiere1996hydrodynamic,
  title={Hydrodynamic escape of hydrogen from a hot water-rich atmosphere: The case of Venus},
  author={Chassefi{\`e}re, E},
  journal={Journal of Geophysical Research: Planets},
  volume={101},
  number={E11},
  pages={26039--26056},
  year={1996},
  publisher={Wiley Online Library},
  doi={10.1029/96JE01951}
}

@article{chassefiere2012evolution,
  title={The evolution of Venus: Present state of knowledge and future exploration},
  author={Chassefi{\`e}re, Eric and Wieler, Rainer and Marty, Bernard and Leblanc, Fran{\c{c}}ois},
  journal={Planetary and Space Science},
  volume={63},
  pages={15--23},
  year={2012},
  publisher={Elsevier},
  doi={10.1016/j.pss.2011.04.007}
}

@article{krissansen2021venus,
  title={Was Venus ever habitable? Constraints from a coupled interior--atmosphere--redox evolution model},
  author={Krissansen-Totton, Joshua and Fortney, Jonathan J and Nimmo, Francis},
  journal={The Planetary Science Journal},
  volume={2},
  number={5},
  pages={216},
  year={2021},
  publisher={IOP Publishing},
  doi={10.3847/PSJ/ac2580}
}

@article{misra2014using,
  title={Using dimers to measure biosignatures and atmospheric pressure for terrestrial exoplanets},
  author={Misra, Amit and Meadows, Victoria and Claire, Mark and Crisp, Dave},
  journal={Astrobiology},
  volume={14},
  number={2},
  pages={67--86},
  year={2014},
  publisher={Mary Ann Liebert, Inc. 140 Huguenot Street, 3rd Floor New Rochelle, NY 10801 USA},
  doi={10.1089/ast.2013.0990}
}

@article{ostberg2023demographics,
  title={The demographics of terrestrial planets in the Venus zone},
  author={Ostberg, Colby and Kane, Stephen R and Li, Zhexing and Schwieterman, Edward W and Hill, Michelle L and Bott, Kimberly and Dalba, Paul A and Fetherolf, Tara and Head, James W and Unterborn, Cayman T},
  journal={The Astronomical Journal},
  volume={165},
  number={4},
  pages={168},
  year={2023},
  publisher={IOP Publishing},
  doi={10.3847/1538-3881/acbfaf}
}

@article{schaefer2016predictions,
  title={Predictions of the atmospheric composition of GJ 1132b},
  author={Schaefer, Laura and Wordsworth, Robin D and Berta-Thompson, Zachory and Sasselov, Dimitar},
  journal={The Astrophysical Journal},
  volume={829},
  number={2},
  pages={63},
  year={2016},
  publisher={IOP Publishing},
  doi={10.3847/0004-637X/829/2/63}
}

@article{schwieterman2016identifying,
  title={Identifying planetary biosignature impostors: spectral features of CO and O4 resulting from abiotic O2/O3 production},
  author={Schwieterman, Edward W and Meadows, Victoria S and Domagal-Goldman, Shawn D and Deming, Drake and Arney, Giada N and Luger, Rodrigo and Harman, Chester E and Misra, Amit and Barnes, Rory},
  journal={The Astrophysical Journal Letters},
  volume={819},
  number={1},
  pages={L13},
  year={2016},
  publisher={IOP Publishing},
  doi={10.3847/2041-8205/819/1/L13}
}

@article{stark2019exoearth,
  title={ExoEarth yield landscape for future direct imaging space telescopes},
  author={Stark, Christopher C and Belikov, Rus and Bolcar, Matthew R and Cady, Eric and Crill, Brendan P and Ertel, Steve and Groff, Tyler and Hildebrandt, Sergi and Krist, John and Lisman, P Douglas and others},
  journal={Journal of Astronomical Telescopes, Instruments, and Systems},
  volume={5},
  number={2},
  pages={024009--024009},
  year={2019},
  publisher={Society of Photo-Optical Instrumentation Engineers},
  doi={10.1117/1.JATIS.5.2.024009}
}

@article{warren2023narrow,
  title={Narrow range of early habitable Venus scenarios permitted by modeling of oxygen loss and radiogenic argon degassing},
  author={Warren, Alexandra O and Kite, Edwin S},
  journal={Proceedings of the National Academy of Sciences},
  volume={120},
  number={11},
  pages={e2209751120},
  year={2023},
  publisher={National Academy of Sciences},
  doi={10.1073/pnas.2209751120}
}

@article{wordsworth2018redox,
  title={Redox evolution via gravitational differentiation on low-mass planets: implications for abiotic oxygen, water loss, and habitability},
  author={Wordsworth, RD and Schaefer, LK and Fischer, RA},
  journal={The Astronomical Journal},
  volume={155},
  number={5},
  pages={195},
  year={2018},
  publisher={IOP Publishing},
  doi={10.3847/1538-3881/aab608}
}

@article{damiano2023reflected,
  title={Reflected spectroscopy of small exoplanets. III. Probing the UV band to measure biosignature gases},
  author={Damiano, Mario and Hu, Renyu and Mennesson, Bertrand},
  journal={The Astronomical Journal},
  volume={166},
  number={4},
  pages={157},
  year={2023},
  publisher={IOP Publishing},
  doi={10.3847/1538-3881/acefd3}
}

@article{reinhard2017false,
  title={False negatives for remote life detection on ocean-bearing planets: lessons from the early Earth},
  author={Reinhard, Christopher T and Olson, Stephanie L and Schwieterman, Edward W and Lyons, Timothy W},
  journal={Astrobiology},
  volume={17},
  number={4},
  pages={287--297},
  year={2017},
  publisher={Mary Ann Liebert, Inc. 140 Huguenot Street, 3rd Floor New Rochelle, NY 10801 USA},
  doi={10.1089/ast.2016.1598}
}

@article{arney2026livingworlds,
  author = {Arney, Giada and Parenteau, Niki and Hinkel, Natalie and Mamajek, Eric and Krissansen-Totton, Joshua and Olson, Stephanie and Schwieterman, Edward and Walker, Sara and Fogarty, Kevin and Kopparapu, Ravi and Lustig-Yaeger, Jacob and Moussa, Mark and Ranjan, Sukrit and Singh, Garima and Sousa-Silva, Clara and Belikov, Ruslan and Frissell, Maxwell and Gilbert-Janziek, Samantha and Kofman, Vincent and Latouf, Natasha and Limbach, Mary Anne and Morgan, Rhonda and Stark, Christopher and Tokadjian, Armen and Ulses, Anna Grace and Wogan, Nicholas and Wong, Mike and Young, Amber},
  title = {{Habitable Worlds Observatory (HWO): Living Worlds Community Working Group: The Search for Life on Potentially Habitable Exoplanets}},
  journal = {arXiv e-prints},
  year = {2026},
  pages = {arXiv:2601.09766},
  eprint = {2601.09766},
  archivePrefix = {arXiv},
  primaryClass = {astro-ph.IM}
}

\end{document}